\documentclass[letterpaper,twocolumn,10pt]{article}
\PassOptionsToPackage{hyphens}{url}
\usepackage{usenix2019_v3}
\usepackage{booktabs}
\usepackage{alltt}
\usepackage{tikz}
\usetikzlibrary{patterns.meta}
\UseMicrotypeSet[protrusion]{alltext-nott}
\definecolor{partmaps}{HTML}{386090}
\definecolor{partsym}{HTML}{6DB260}
\definecolor{partrel}{HTML}{EDC948}
\definecolor{partini}{HTML}{EC7475}
\tikzset{
  maps/.style={fill=partmaps},
  sym/.style={fill=partsym},
  rel/.style={fill=partrel},
  ini/.style={fill=partini,postaction={pattern={Lines[angle=45,
    distance=1.5pt,line width=0.45pt]},pattern color=white}},
  oth/.style={fill=white},
}

\newcommand{\code}[1]{\texttt{\pdfnoligatures\font\detokenize{#1}}}

\begin{document}

\date{}

\title{\Large \bf Faster Program Loading on Linux}

\author{
{\rm Rui Ueyama}\\
The University of Tokyo\\
{\rm\normalsize ruiu@is.s.u-tokyo.ac.jp}
\and
{\rm Takahiro Shinagawa}\\
The University of Tokyo\\
{\rm\normalsize shina@is.s.u-tokyo.ac.jp}
}

\maketitle

\begin{abstract}

Loading a program on Linux is slow if the program depends on many or
large shared libraries. Some programs take 100 milliseconds or more
to reach \code{main}
even when all the files are in the page cache. The
main reason for this slowness is that the loader does too much work
at startup. It
builds the complete memory image of the process, serially, before the
program runs, although the process often
uses only a fraction of that image.

We speed up loading by changing how the linker, the loader and the
kernel share the work. First, the linker records which library
defines each imported symbol, so that the loader does not have to
search for it. Second, the linker stores relocations in a form that
the kernel can apply, and the kernel applies them when a page is
first accessed. Third, the loader does what remains, mapping files and resolving
symbols, with multiple threads. For the first two, we extended ELF in a
compatible way, so files produced by our linker still load on an
unmodified Linux system, but without the speedup. Unlike prelinking,
our design is compatible with ASLR.

With our prototype, twelve programs, including FFmpeg, Clang and
LibreOffice, load 2.7x to 11x faster. For example, FFmpeg reaches
\code{main} in 20\,ms instead of 104\,ms. When these programs return from
\code{main} immediately, they also exit with 26 to 76\% less
private dirty memory,
because relocations are applied only to the pages that the program touches.
\end{abstract}

\section{Introduction}

Loading a program on Linux is slow if the program depends on many or
large shared libraries. For example, FFmpeg on Fedora~45 is linked
to about 320 libraries to support various multimedia formats. On our
test machine, it takes 104\,ms until its \code{main} function is called,
even if all the libraries are in the page cache. Blender, a computer graphics program,
takes even longer on the same system, 317\,ms. In these cases, the
processor goes through roughly 330 million to 1 billion cycles just to build the
complete memory image of a new process. Why does it take that many cycles
to get a program ready to run, and how can we make it faster?

Our measurements show that this time goes mainly to four kinds of work:
(1) mapping shared libraries into memory, (2) resolving symbols, (3)
applying relocations and (4) running initializers, such as the
constructors of C++ global variables.
Initializers execute application code, so we focus on the
first three, which together take 79 to 95\% of the time in the
programs that we tested.
Each takes long for its own reason.

\begin{enumerate}
\item The loader loads the libraries one after another. For each
  library, it finds the file, opens it, reads its headers and maps its
  segments with \code{mmap}. This takes about nine system calls
  per library.

\item An ELF file lists the symbols and the libraries that it needs,
  but nothing connects the two. For example, if an executable calls
  \code{printf}, which the linker found in \code{libc.so} at link time,
  the loader still does not know where to find that symbol. It therefore has
  to search the loaded libraries one by one for each symbol.

\item Applying relocations writes to the pages of the data segments.
  Each first write to a page causes a copy-on-write fault.
  Yet programs rarely need all of these pages.
\end{enumerate}

We speed up loading by parallelizing the loader and by moving part of its
work to the linker and to the kernel.

\begin{enumerate}
\item The loader loads the libraries and resolves their symbols with
  multiple threads instead of one library after another.

\item The linker records for each imported symbol which library defines
  it. With this record, the loader does not have to search the libraries
  for each symbol. This mechanism is known as a \emph{two-level namespace}.

\item The kernel applies the relocations of a page when the program first
  accesses the page, instead of the loader applying all of them up front.
  This mechanism is known as \emph{page-in linking}. A new system call,
  \code{mfixup}, lets the loader tell the kernel how to relocate
  each page.
\end{enumerate}

Recent work has shown that relocations can be applied lazily on Linux,
by an eBPF program that runs at page-fault
time~\cite{zussman26bpffault}. Lazy relocation alone, however, does not
make a program with many libraries load fast. In eight of the twelve
programs that we tested, relocation takes only 7 to 16\% of the load
time, and symbol resolution takes most of the rest.

Historically, loading was not always this slow. A statically linked
executable loaded at a fixed address needs almost no work at startup.
Because all its addresses are known at link time, the linker has already
resolved its symbols and applied its relocations. The kernel maps the
file, and the program is ready to run. Shared libraries, in contrast,
are loaded at addresses that are not known until run time, so the loader
has to do this work every time a program starts. To reduce this cost, lazy
binding was introduced together with shared libraries. It postpones the
resolution of a function until its first call. Prelinking~\cite{jelinek04prelink} was
added later to make loading even faster. It assigns each shared library on a
system a unique address range and relocates the libraries on disk
beforehand, so that at run time the loader only has to map them into
memory. Fedora and RHEL enabled prelinking by default in the
2000s~\cite{edge09prelink}.

Both, however, weaken security. Lazy binding needs
function pointers that stay writable while the program runs. By
overwriting these pointers, an attacker can transfer control to code of
their choice. Eager binding reduces the attack surface by resolving all
symbols at startup and then making the pointers read-only.

Prelinking is fundamentally
incompatible with address space layout randomization (ASLR), which loads
the libraries and, if the executable is position-independent (PIE), the
executable itself at random addresses chosen at run time. Prelinking
also caused trouble in practice. Its result was specific to the
libraries installed on a system, so it had to be redone whenever any of
them was updated. Because it modified
the files on disk, tools that check file integrity raised false alarms.
For these
reasons, Fedora and RHEL turned prelinking off in the
2010s~\cite{fesco13prelink}.
ASLR and eager binding are
now the default in major distributions including Fedora, RHEL and Ubuntu.
With these defaults, a program pays the full cost of dynamic linking at
every start.

We show that loading can be made fast again without giving
up ASLR or eager binding, and without precomputing anything for a
particular system.
We reuse Solaris's ELF extension for the two-level
namespace~\cite{oracle-direct} and define a new ELF extension for
page-in linking. We made a few changes to the mold
linker~\cite{mold} to support both. The file format, however, stays
backward compatible. Files produced this way still load on an unmodified
Linux system, but without the speedup.

We evaluated our prototype with twelve large programs, including FFmpeg,
Clang, LibreOffice and Blender. They load 2.7x to 11x faster. For
example, FFmpeg reaches \code{main} in 20\,ms instead of 104\,ms, and
Blender in 64\,ms instead of 317\,ms. When the twelve programs return
from \code{main} immediately, they also exit with 26 to 76\% less
private dirty memory because relocations are applied only to the pages
that the program touches.

Saving tens of milliseconds per process may not seem like much, but it
adds up when a program is started many times. For example, LLVM
developers reported that their test suite, which consists of many short
runs of large executables, took 224 seconds instead of 126 after their
compiler began to produce PIEs by default. They attributed the slowdown
to the relocations applied at every start~\cite{llvm-pie-testing}.
We observed the same effect on our machine. The test suite of LLVM~15,
a release from that time, takes 85 seconds with PIEs instead of 66
seconds with non-PIEs. Our techniques remove almost all of this cost,
and the suite finishes in 66 seconds even with PIEs.

The contributions of this paper are as follows:
\begin{itemize}
\item We analyze the load time of twelve programs on a current Linux
  distribution and show that mapping libraries, resolving symbols and
  applying relocations dominate it.
\item We design page-in linking for Linux, which consists of a chained
  fixup format for ELF and an unprivileged system call, \code{mfixup}.
  To the best of our knowledge, this is the first chained fixup format
  for ELF. Unlike the chained fixups of macOS, it is backward
  compatible, so files in the new format still load on existing
  loaders. ASLR and eager binding stay enabled, and nothing has to be
  precomputed for a particular system.
\item We show that loading on Linux becomes faster when the loader maps
  libraries and resolves symbols in parallel.
\item We evaluate the design with twelve programs and show that
  they start faster with less private dirty memory.
\end{itemize}

\section{Breakdown of Load Time}
\label{sec:survey}

When a program is executed, the kernel maps the executable and the
loader into a new address space and passes control to the loader. The
loader maps the shared libraries that the executable needs, resolves
symbols, applies relocations and runs the initializers of the libraries.
It then jumps to the entry point of the executable, where the startup
code runs the initializers of the executable itself and calls
\code{main}. We call the time from the loader's first instruction to
the call of \code{main} the \emph{load time}.

We measured the load time of 25 commands, with all their files in the
page cache, on an AMD Ryzen Threadripper 7980X machine running
Fedora~45. A program with a few small libraries, such as
\code{bash} or \code{git}, loads in about 0.4 milliseconds. The load
time grows with the amount of library code. For the rest of this paper,
we chose twelve programs that take at least 9\,ms to load.
Some of them, such as Clang, Node.js and rustc, have a few huge
libraries. Others, such as GIMP, FFmpeg and Blender, have many
libraries. When the
twelve programs return from \code{main} immediately, the loader takes 27
to 95\% of the entire run.

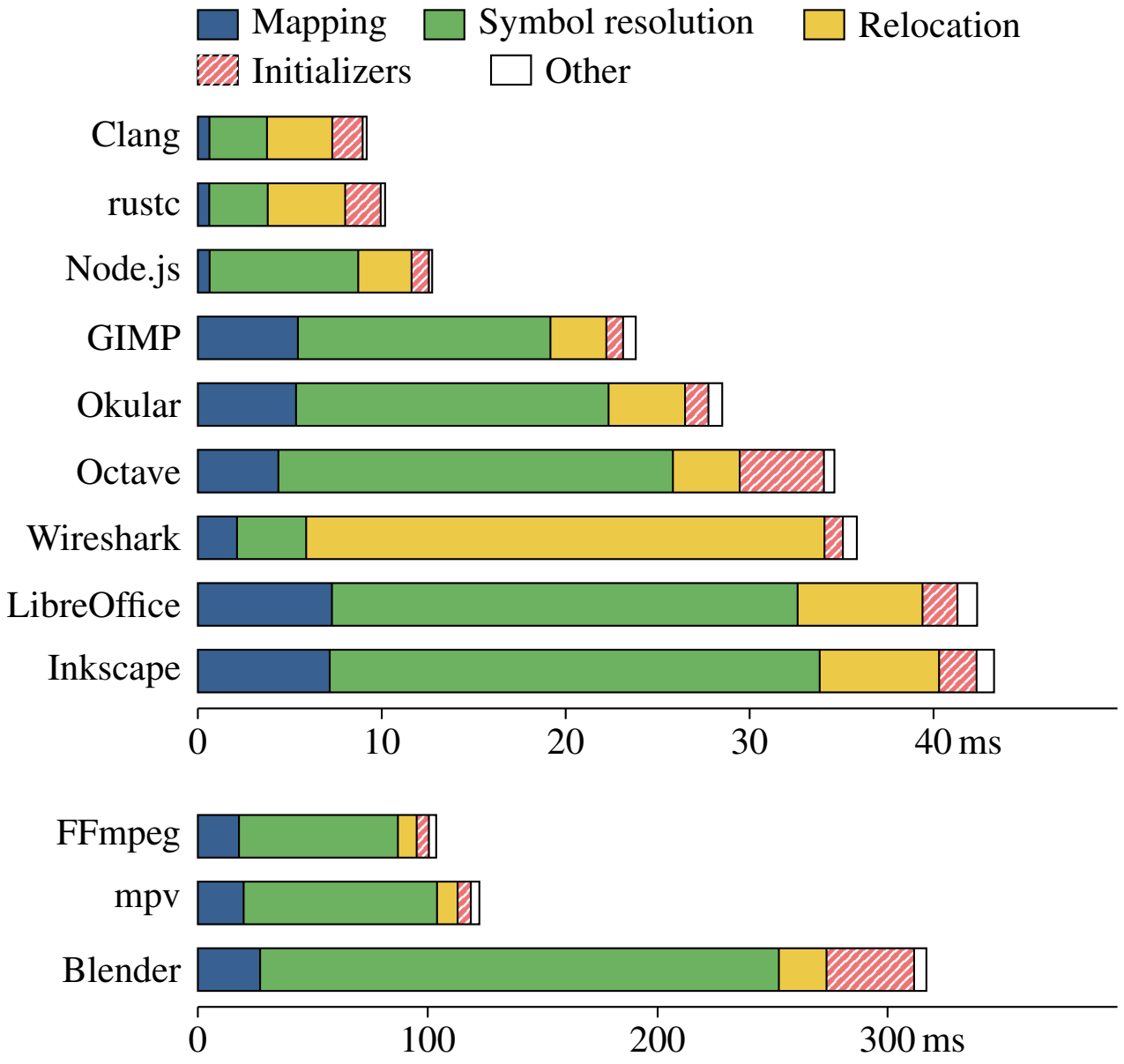
\begin{figure}[t]
\centering
\begin{tikzpicture}[x=1mm,y=1mm,font=\footnotesize]
  \def\barh{3.2}
  \def\barp{5.0}
  \def\mmperms{1.38}
  \def\axisskip{7.4}
  \foreach \sty/\lab/\x/\y in {maps/Mapping/0/4.0,
      sym/Symbol resolution/17/4.0, rel/Relocation/45.5/4.0,
      ini/Initializers/0/0.6, oth/Other/22/0.6} {
    \draw[\sty] (\x,\y) rectangle (\x+3,\y+2.2);
    \node[anchor=west,inner sep=0] at (\x+4,\y+1.1) {\lab};
  }
  \foreach \prog/\vl/\vs/\vr/\vi/\vo/\fold [count=\n] in {
      Clang/0.63/3.13/3.55/1.65/0.22/1,
      rustc/0.62/3.18/4.21/1.93/0.24/1,
      Node.js/0.64/8.08/2.90/0.94/0.18/1,
      GIMP/5.44/13.73/3.04/0.91/0.69/1,
      Okular/5.34/16.99/4.16/1.27/0.75/1,
      Octave/4.38/21.45/3.63/4.58/0.57/1,
      Wireshark/2.13/3.76/28.18/1.00/0.76/1,
      LibreOffice/7.29/25.32/6.79/1.90/1.07/1,
      Inkscape/7.17/26.64/6.49/2.04/0.95/1,
      FFmpeg/17.89/69.13/8.16/5.31/3.18/8,
      mpv/19.92/84.13/8.94/5.76/3.70/8,
      Blender/27.08/225.64/20.73/38.10/5.34/8} {
    \pgfmathsetmacro\y{-\barp*\n-(\n>9)*\axisskip}
    \pgfmathsetmacro\mslen{\mmperms/\fold}
    \pgfmathsetmacro\vt{\vl+\vs+\vr+\vi+\vo}
    \pgfmathsetmacro\xa{\mslen*\vl}
    \pgfmathsetmacro\xb{\mslen*(\vl+\vs)}
    \pgfmathsetmacro\xc{\mslen*(\vl+\vs+\vr)}
    \pgfmathsetmacro\xd{\mslen*(\vl+\vs+\vr+\vi)}
    \pgfmathsetmacro\xe{\mslen*\vt}
    \fill[maps] (0,\y) rectangle (\xa,\y+\barh);
    \fill[sym] (\xa,\y) rectangle (\xb,\y+\barh);
    \fill[rel] (\xb,\y) rectangle (\xc,\y+\barh);
    \fill[ini] (\xc,\y) rectangle (\xd,\y+\barh);
    \fill[oth] (\xd,\y) rectangle (\xe,\y+\barh);
    \foreach \x in {\xa,\xb,\xc,\xd}
      \draw (\x,\y) -- (\x,\y+\barh);
    \draw (0,\y) rectangle (\xe,\y+\barh);
    \node[anchor=east,inner sep=0] at (-1.2,\y+\barh/2) {\prog};
  }
  \foreach \y/\fold/\step/\last in {-\barp*9-1.2/1/10/4,
      -\barp*12-\axisskip-1.2/8/100/3} {
    \draw (0,\y) -- (\mmperms*50,\y);
    \foreach \k in {0,...,\last} {
      \pgfmathtruncatemacro\ms{\k*\step}
      \pgfmathsetmacro\x{\mmperms*\ms/\fold}
      \draw (\x,\y) -- (\x,\y-0.8);
      \node[anchor=north,inner sep=0] at (\x,\y-1.4)
        {\ms\ifnum\k=\last\rlap{\,ms}\fi};
    }
  }
\end{tikzpicture}
\caption{\label{fig:breakdown}Load time of twelve programs on
Fedora~45. The bars of FFmpeg, mpv and Blender are on a different
scale.}
\end{figure}

Figure~\ref{fig:breakdown} shows where the load time of these programs
goes.
Mapping takes longer as the number of libraries grows.
Symbol resolution is the largest part for nine of the twelve programs,
in which it takes 58 to 71\% of the load time.
Relocation is the largest part for Clang, rustc and Wireshark. The
initializers take 18\% and 19\% of the load time of Clang and rustc
and 13\% or less in the other programs.
The rest, shown as ``Other'', is mainly the check of symbol versions and
the \code{mprotect} calls that make relocated data read-only.

To get this breakdown, we added time stamps to glibc's loader. Because
glibc applies relocations while resolving symbols, we timed the symbol
lookups in separate runs and subtracted their time from the relocation
time. An initializer can itself load libraries with \code{dlopen}. For
example, FlexiBLAS, a linear algebra library that Octave and Blender
use, loads its implementation in this way. We count the loader's work for such
libraries in the loader's parts, not in the initializers.

Table~\ref{tab:units} lists how
many libraries, symbol lookups and relocations each program has and how
long one of them takes on average.
Below, we look at each kind of work in detail.

\begin{table}[t]
\centering
\small
\setlength{\tabcolsep}{3pt}
\begin{tabular}{@{}lrrrrrr@{}}
\toprule
 & \multicolumn{2}{c}{Mapping} & \multicolumn{2}{c}{Symbol resolution}
 & \multicolumn{2}{c}{Relocation} \\
\cmidrule(lr){2-3}\cmidrule(lr){4-5}\cmidrule(l){6-7}
Program & Libraries & \textmu s & Lookups & \textmu s & Count & ns \\
\midrule
Clang       &  12 & 52.3 &  25,851 & 0.12 &   343,844 & 10.3 \\
rustc       &  12 & 51.9 &  27,175 & 0.12 &   306,846 & 13.7 \\
Node.js     &  13 & 49.5 &  62,362 & 0.13 &   155,080 & 18.7 \\
GIMP        & 119 & 45.8 &  40,787 & 0.34 &   178,695 & 17.0 \\
Okular      & 113 & 47.2 &  71,363 & 0.24 &   229,710 & 18.1 \\
Octave      &  94 & 46.6 &  68,642 & 0.31 &   191,882 & 18.9 \\
Wireshark   &  45 & 47.2 &  16,779 & 0.22 & 2,004,180 & 14.1 \\
LibreOffice & 149 & 48.9 &  69,605 & 0.36 &   498,350 & 13.6 \\
Inkscape    & 150 & 47.8 &  93,538 & 0.28 &   375,879 & 17.3 \\
FFmpeg      & 317 & 56.4 &  77,891 & 0.89 &   507,916 & 16.1 \\
mpv         & 336 & 59.3 &  80,920 & 1.04 &   530,515 & 16.8 \\
Blender     & 418 & 64.8 & 229,011 & 0.99 & 1,363,116 & 15.2 \\
\bottomrule
\end{tabular}
\caption{\label{tab:units}Number of libraries, symbol lookups and
relocations of the twelve programs. The \textmu s and ns columns show the
average time per library, per lookup and per relocation.}
\end{table}

\subsection{Mapping}
For each library, the loader opens the file,
reads its headers, maps its segments with \code{mmap} and then closes
the file descriptor. A library typically has four segments, each of which needs
its own \code{mmap} call. In total, the loader makes about nine system
calls per library.

An ELF file has a table called the \emph{dynamic section}
(\code{.dynamic}) to hold the information for dynamic linking.
Each entry of the table consists of a tag and a value. For
example, \code{DT_NEEDED} entries give the names of the libraries that
the file depends on, and a \code{DT_SYMTAB} entry gives the address of the
symbol table of the same file. Reading the dynamic section and the
tables that it refers to causes minor page faults, because the loader
is the first to access the mapped file.

Mapping a library takes about 46 to 65\,\textmu s in the programs that we
measured. Of that, about 26\,\textmu s is spent in system calls and
14\,\textmu s in page faults.
These two numbers are almost the same for every library,
because the speed of the system calls used in this step does
not depend on the size of the file.
The rest is the loader's own code.

\subsection{Symbol resolution}
\label{sec:symbols}
An ELF file contains a symbol table.
Each symbol in it is either \emph{defined} or \emph{undefined}. A
defined symbol gives a name to an address in the same file. An undefined
symbol has to be resolved to a defined symbol of the same name in
another file that is loaded into the same process. For example, an
executable that calls \code{printf} has it as an undefined
symbol, and \code{libc.so} has it as a defined one. The loader matches
the two.

The file also has \code{DT_NEEDED} entries for the libraries that it
depends on, but nothing connects them to the symbol table. When the
linker creates the file, it knows which library defines each undefined
symbol. In the example above, the linker found \code{printf} in \code{libc.so}
and added a \code{DT_NEEDED} entry for \code{libc.so}. However, it did
not record that \code{printf} comes from \code{libc.so}. This may seem
odd, but it is how ELF works.

Because of this, the loader has to search for the definition of each
undefined symbol, which can be in \emph{any} of the loaded files. This
is called a \emph{flat namespace}. The
loader first puts all loaded files, including the executable, into one
list in breadth-first order of their dependencies. The executable
comes first, then the libraries that it depends on, then the libraries
that those depend on, and so on. For each undefined symbol, the loader
visits the files in this list one by one until it finds a definition.
A lookup thus gets slower as the number of libraries grows.
Resolving a symbol takes 0.12\,\textmu s on
average for Clang with 12 libraries but 1.04\,\textmu s for mpv with 336
(Table~\ref{tab:units}).

\subsection{Relocation}
\label{sec:relocation}
A relocation marks a location in an ELF file
and has a symbol and a type. Applying a relocation means writing the
address of the symbol to that location in the way that the type
specifies.

Object files contain relocations, and the linker applies most of them.
Some relocation types specify a relative address, which is the distance
from the location to the symbol. The linker can generally apply a
relocation of such a type if the symbol is in the same output file.
ASLR randomizes only the base address of a file, so all segments of the
file move by the same amount, and the distances within it do not change.
Other types specify an absolute address, which the linker cannot fill in
because it does not know the run-time base address. Relocations of these
types are left to the loader.

There are two kinds of relocations for absolute addresses. The first is
for a pointer to a symbol that may be defined in another file. The
loader resolves the symbol and writes its address to the location. The
second, called a \emph{relative relocation}, is for a pointer to a
location in the same file. The linker creates a file as if its
base address were 0.
For a relative relocation, the loader simply adds the actual base
address to get the final address.

For our twelve test programs, applying a relocation takes 10 to 19\,ns
on average. Much of this time is spent in the kernel, because the first
write to each page causes a copy-on-write fault. These faults account
for 36 to 82\% of it.

The relocation time grows with the number of statically initialized
pointers in a program. Wireshark has about 2 million
relocations (Table~\ref{tab:units}), and applying them takes 28\,ms.
The program has so many relocations because it contains a large number of tables
that describe network protocols, which in turn contain many pointers to
string literals.

The loader applies all relocations up front because it does not know
which pages the program will actually use. Each relocated page becomes a
private copy, which the kernel cannot share with other processes or
drop when memory is short.

\subsection{Initializers}
\label{sec:inits}
The loader calls the initializers of
the libraries, such as the constructors of C++ global variables.
The compiler puts the initialization code of each source file into a
function and puts a pointer to that function into a section called
\code{.init_array}. The linker combines these pointers into one array
and records its address and size in the dynamic section. The loader
calls the
functions in the array one by one.

What an initializer does is up to its library. In FFmpeg, for example,
OpenAL Soft (an audio library)
precomputes the filter tables of its resamplers, which
takes 38\% of the time of FFmpeg's initializers. In Blender,
OpenImageIO (an image library)
makes about 12,000 allocations to build a table of strings,
which takes more than a quarter of
the time of Blender's initializers.
To the loader, initializers are just opaque functions.

\section{Design Principles}

In making program loading faster, we follow three principles. First, we
aim to reduce the amount of work at load time rather than to do the same
work faster. The fastest loader is one that does nothing. For the work
that we cannot eliminate, we aim to shorten the wall-clock time by
multithreading.

Second, we do not trade security for speed. Security features such as
ASLR and eager binding were introduced at the cost of slower loading,
and that trade-off has already been made. Recovering the speed by
turning them off would therefore be pointless. Our design has to be as
secure as the current default settings.

Third, we stay compatible with existing systems. If necessary, we can
change the linker, the loader and the kernel and extend the ELF file
format, but we cannot expect all binaries to move to the new format.
A file in the new format has to run on an existing system, and a new
system has to run existing files.

However, when a program moves to the new format, its behavior does not have to
stay the same in every detail. Changes in a few corner cases are
acceptable if they are a reasonable trade-off. For example, with the
two-level namespace, a library that is intended to replace functions of
another library, such as \code{malloc} and \code{free}, stops working.
For such cases, we provide workarounds
(\S\ref{sec:twolevel}).

\section{Design and Implementation}

Following these principles, our design changes when the work of loading
is done. Today, the loader builds the complete memory image of a
process at startup.
With page-in linking, we move relocation later, to page-fault time (\S\ref{sec:pagein}).
With the two-level namespace, we move part of symbol resolution
earlier, to link time (\S\ref{sec:twolevel}).
Mapping and the rest of symbol resolution
stay at startup, and a parallel loader does them on multiple threads (\S\ref{sec:loader}).
We also make two smaller improvements to
reduce the number of page faults (\S\ref{sec:boilerplate},
\S\ref{sec:rodynamic}). This section describes the design for x86-64.
We discuss other architectures in \S\ref{sec:discussion}.

\subsection{Page-in linking}
\label{sec:pagein}

Page-in linking moves the responsibility for applying relocations from
the loader to the kernel. The kernel applies the relocations of a page
lazily, in its page fault handler, when the page is accessed for the
first time. OS/2 adopted this technique in version~2.0, and macOS in
version~13~\cite{deitel92os2,apple-wwdc22-linkfast}.

Page-in linking has three advantages. First, it makes loading
faster, because the loader causes fewer page faults. Second, it reduces
memory usage, because only the pages that a process accesses are
relocated. Third, the kernel can discard a relocated page
under memory pressure unless the program has written to it, because it
can reapply the relocations to restore the page. In contrast, a
page that the loader has relocated needs to be paged out rather than
discarded, because the kernel does not know how to restore it.

\subsubsection{Chained fixups}
\label{sec:chain}

With page-in linking, the loader passes information about the
relocations of a file to the kernel when it maps the file into memory.
This information must be small, or the advantages of page-in linking
diminish. For this reason, we use \emph{chained fixups} instead of the
regular relocation table for page-in linking. A chained fixup is a
relocation that is stored at the place that it relocates, so the kernel
finds it in the page itself. This technique has been used by various
operating systems, including 16-bit Windows, OS/2 since Warp~4 and
macOS since version~12~\cite{chen06win16,ibm96lx,apple-xcode13}.

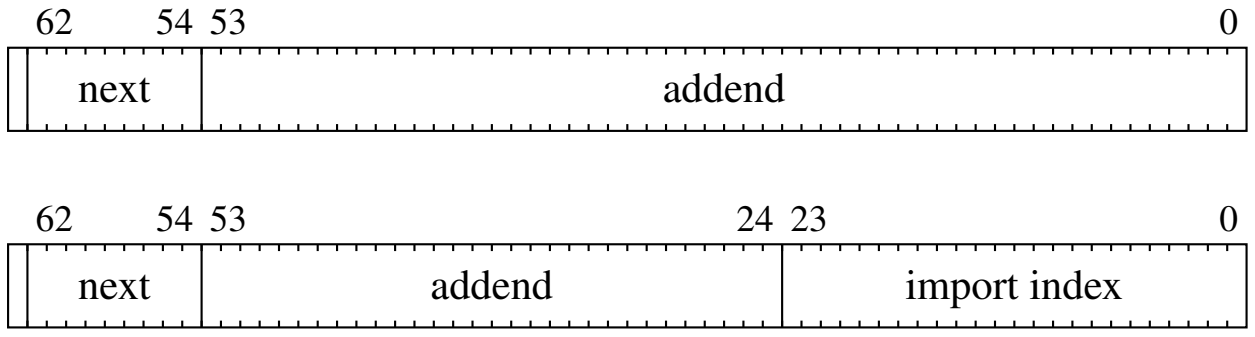
\begin{figure}[t]
\centering
\begin{tikzpicture}[x=1.28mm,y=1mm,font=\footnotesize,line width=0.4pt]
  \def\boxh{5.5}
  \def\upper{13}
  \def\base{1.9}
  \foreach \y in {\upper,0} {
    \draw (0,\y) rectangle (64,\y+\boxh);
    \foreach \bit in {1,...,63} {
      \draw (\bit,\y) -- (\bit,\y+0.45);
      \draw (\bit,\y+\boxh) -- (\bit,\y+\boxh-0.45);
    }
    \draw (1,\y) -- (1,\y+\boxh);
    \draw (10,\y) -- (10,\y+\boxh);
    \node[anchor=base,inner sep=0pt] at (5.5,\y+\base) {next};
    \node[anchor=south west,font=\scriptsize,inner sep=0pt] at (1.375,\y+\boxh+0.8) {62};
    \node[anchor=south east,font=\scriptsize,inner sep=0pt] at (9.625,\y+\boxh+0.8) {54};
    \node[anchor=south west,font=\scriptsize,inner sep=0pt] at (10.375,\y+\boxh+0.8) {53};
    \node[anchor=south east,font=\scriptsize,inner sep=0pt] at (63.625,\y+\boxh+0.8) {0};
  }
  \node[anchor=base,inner sep=0pt] at (37,\upper+\base) {addend};
  \draw (40,0) -- (40,\boxh);
  \node[anchor=south east,font=\scriptsize,inner sep=0pt] at (39.625,\boxh+0.8) {24};
  \node[anchor=south west,font=\scriptsize,inner sep=0pt] at (40.375,\boxh+0.8) {23};
  \node[anchor=base,inner sep=0pt] at (25,\base) {addend};
  \node[anchor=base,inner sep=0pt] at (52,\base) {import index};
\end{tikzpicture}
\caption{\label{fig:chain}The two kinds of chained fixup entry. Bit 63
is 0 for a rebase (top) and 1 for a bind (bottom). Scaling \textit{next}
by 8 gives the offset of the next fixup in the 4\,KiB page. The chain
ends at a fixup whose \textit{next} is zero.}
\end{figure}

In our design, a chained fixup can represent a relocation that applies
to an aligned 8-byte word. Counting each file once, we encode 99.7\%
of the relocations in our twelve test programs as chained fixups.
Figure~\ref{fig:chain} shows the format of a chained fixup entry.
For each 4\,KiB page, the kernel is given the offset of the first fixup
in the page. From there, it can find all fixups in the same page by
following the \emph{next} field, which contains the offset of the next
fixup. A chain does not cross a page boundary, so the kernel can
relocate a page without reading any other page. There are two kinds of
fixups:

\begin{enumerate}
\item A \emph{rebase} represents a relative relocation.
  The kernel overwrites a rebase fixup with the base address of the file
  plus the addend.
\item A \emph{bind} refers to a symbol. To keep the kernel simple,
  symbol resolution remains a task for the loader. The loader resolves
  all symbols used in chained fixups at startup and writes their values
  to a table, which we call the \emph{import
  table}. Such a value is the address of a symbol in most cases, but it
  can also be, for example, the offset of a thread-local variable. The
  loader then passes the address of the import table to the kernel. A
  bind fixup holds an index into the import table and an addend. On a
  page fault, the kernel overwrites a bind fixup with the value at
  that index in the import table plus the addend.
\end{enumerate}

Bind fixups are 20\% of the chained fixups in the twelve programs, and
more than half of them are in data such as C++ vtables rather than in
the GOT.

For compatibility with existing loaders, all relocations are kept in
the regular relocation tables, including the ones that are also
represented as chained fixups. In each table, the chained relocations
come first, followed by the ones that cannot be chained, such as
relocations for TLS descriptors and copy relocations.

\begin{figure}[t]
\centering
\begin{minipage}{\columnwidth}
\begin{alltt}
 struct chain_table \{
   u32 pagesz;      // size of a page
   u32 nrela;       // chained data relocations
   u32 nplt;        // chained PLT relocations
   u32 nimports;    // number of imports
   u32 imports_off; // offset of imports
   u32 nranges;     // number of ranges
   u32 ranges_off;  // offset of ranges
 \};

 struct chain_import \{
   u32 sym : 24;    // symbol index
   u32 tag : 8;     // tag in Table \ref{tab:tags}
 \};

 struct chain_range \{
   void *addr;     // address of the first page
   u64 len;        // length in bytes
   u32 chains_off; // offset of chains
 \};
\end{alltt}
\end{minipage}
\caption{\label{fig:chaintable}The chain table, which describes the
chained fixups of a file. \code{DT_CHAIN} gives its address. The
offsets are in bytes from the start of the table.}
\end{figure}

\begin{table}[t]
\centering
\small
\begin{tabular}{@{}cl@{\hspace{8pt}}l@{}}
\toprule
Tag & Relocation type & Description \\
\midrule
0 & \code{GLOB_DAT} or \code{X86_64_64} & Address \\
1 & \code{JUMP_SLOT} & Address for a PLT slot \\
2 & \code{DTPMOD64} & TLS module ID \\
3 & \code{DTPOFF64} & Offset in the TLS block \\
4 & \code{TPOFF64} & Offset from the thread pointer \\
\bottomrule
\end{tabular}
\caption{\label{tab:tags}The tags of an import and their corresponding
x86-64 relocation types.}
\end{table}

We defined a new dynamic section entry, \code{DT_CHAIN}, to point
to the table shown in Figure~\ref{fig:chaintable}.
The linker places the table in a new section, \code{.chain.dyn}.
The table starts with a \code{chain_table} structure, and the arrays of
imports, ranges and chains follow it.
The \emph{pagesz} field is the page
size that the chains assume, which is the smallest page size of the
architecture (4\,KiB on x86-64). The array at \emph{imports\_off} tells the loader how to
fill the import table. Each array entry holds a symbol index and a tag.
The tag says which value of the
symbol goes into the import table, as shown in Table~\ref{tab:tags}.
The table has a \emph{range} for each writable segment.
Each range describes the chains from \emph{addr} to \emph{addr} + \emph{len},
where \emph{addr} is a multiple of \emph{pagesz}.
The array at its \emph{chains\_off} holds
the offset of the first fixup of each page, and the loader passes it to
the kernel as it is.

If a range does not end at a page boundary, the kernel fills the rest of
the page with zeros when the page is faulted in.
This is used to clear the beginning of the zero-initialized data
of a segment, known as BSS, which immediately follows the initialized
data. Without this feature, the loader would have to
fault in the page just to zero its tail.

ELF has two relocation tables, one for data and one for the PLT. The
\emph{nrela} and \emph{nplt} fields are the numbers of relocations at
the beginning of each that are also represented as chained fixups.
PLT slots are chained only in a file that requests eager binding,
because lazy binding would read the initial value of a slot.
When reading the regular relocation tables, our new loader skips the
relocations that are also in the chains. A loader that does not understand chained fixups
ignores the \code{DT_CHAIN} entry and applies all relocations eagerly,
overwriting the chained fixup words. The outcome
is the same, except that the relocations are not applied lazily.
Thus the chained fixup format is backward compatible.

This compatibility costs file size. RELR~\cite{chaudhry17relr}, a
compact table for relative relocations, cannot describe
a chained word. RELR \emph{adds} the base address of the file to the
word to be relocated, so we cannot store a chained fixup in that word.
Therefore, relative relocations must stay in the regular relocation
table, RELA, whose entries \emph{overwrite} the word. A RELA entry takes
24 bytes. Because Fedora builds its packages with RELR, the files that
the twelve programs load are in total 5.5\% larger than Fedora's
prebuilt binaries. The growth is largest for Wireshark, at 38\%.

\subsubsection{The mfixup system call}
\label{sec:mfixup}

We defined a new unprivileged system call, \code{mfixup}, to let the
loader inform the kernel about chained fixups
(Figure~\ref{fig:mfixup}).

\begin{figure}[t]
\centering
\begin{minipage}{\columnwidth}
\begin{verbatim}
  struct mfixup_range {
    void *addr;
    size_t len;
    u16 *chains;
  };

  struct mfixup_table {
    size_t pagesz;
    void *base;
    size_t nimports;
    u64 *imports;
    size_t nranges;
    struct mfixup_range *ranges;
  };

  int mfixup(struct mfixup_table *table);
\end{verbatim}
\end{minipage}
\caption{\label{fig:mfixup}The \code{mfixup} system call.}
\end{figure}

The loader calls \code{mfixup} once for each file to register the
file's chained fixups. Each range is
\emph{len} bytes from \emph{addr} and must be a private
file mapping, and its \emph{chains} field
gives the offset of the
first fixup of each page. In \code{mfixup_table}, \emph{pagesz} is the page size that the
chains assume, \emph{base} is the base address of the file, and
\emph{imports} points to the import table.
The kernel copies the \emph{chains} and \emph{imports} arrays to kernel
memory, so it does not depend on user memory at a page
fault, and the process cannot change the fixups after the call. The
copies are limited to 16\,MiB per call and are charged to the memory
cgroup of the process. After the call, the loader frees its import
table.

\code{mfixup} verifies that each range is a writable mapping and
not sealed with \code{mseal}. The chains are verified when
they are applied. If a chain is malformed, accessing its page raises
\code{SIGBUS}. If the kernel does not have \code{mfixup} or the system
call fails for another reason, the loader applies the fixups itself.

After calling \code{mfixup}, the process can make a mapping read-only
with \code{mprotect}. The loader does so for some of the data with
relocations, such as the GOT, to protect the pointers in it from being
overwritten. The kernel still applies the fixups when a page fault
occurs in such a mapping. We do not consider this a violation of the
write protection, because the fixups
were registered while the mapping was writable. Some systems enforce a
W\^{}X policy to prohibit a process from executing memory that it
has written to. The \code{mfixup} call cannot be used to circumvent such a
policy, because the kernel treats it as a write to
the mappings.

A page with chained fixups is in one of three states during its life. Linux
already has all three, so we did not have to add a new page state to
the kernel for \code{mfixup}.

\begin{enumerate}
\item A page is \emph{absent} until it is accessed. It is not in the
  page table. When the process accesses it, the page fault handler
  allocates a new page, copies the contents from the file, applies the
  fixups to the copy, and maps it.
\item A page is \emph{clean} if the kernel has applied its fixups but
  the process has not written to it. The kernel can discard such a
  page, which then returns to the absent state, because it can rebuild
  the page from the file and the chained fixups. It is handled in the same way as a
  page that is marked as discardable by \code{madvise} with
  \code{MADV_FREE}.
\item A page becomes \emph{dirty} when the process writes to it. The
  kernel treats it as ordinary anonymous memory from then on, so the
  write is never lost.
\end{enumerate}

If a page is already mapped when \code{mfixup} is called, the kernel
applies its fixups immediately if the page is dirty, and unmaps it
otherwise. The fixups of an unmapped page are applied when the page is
accessed again.

The kernel attaches its copy of \code{mfixup_table} to the VMAs of the
ranges, the structures that describe the mappings of a process. The page fault
handler finds it through the VMA of the faulting address. When a VMA is
split, for example because \code{mprotect} makes a part of it read-only,
both parts share the copy. After \code{fork}, the child's VMAs refer to
it as well, and the pages that are already relocated are shared
copy-on-write, like any other private page.

A new system call is not the only way to apply fixups at page-fault
time. Our first prototype used bpf\_fault, a proposed
mechanism for running eBPF programs at page-fault
time~\cite{zussman26bpffault}, instead. We later replaced it
with \code{mfixup} for three reasons. First, eBPF is a way for users to
customize the kernel, but page-in linking is not a customization. It is
a feature that all ELF files on a system can use, so we believe it
should not depend on an eBPF program that an administrator has to load
in advance. Second, the kernel could not discard a page that the eBPF
program had relocated, because bpf\_fault did not provide a way to mark
a modified page as clean. Third, eBPF was slower. Applying the fixups of
a page took 1.3x to 2.6x longer with eBPF than with native code.

\subsection{Two-level namespace}
\label{sec:twolevel}

Solaris has supported a two-level namespace under the name
\emph{direct binding} since Solaris~8, released
in 2000~\cite{sun-solaris8-supplement,oracle-direct}. It works as
follows. When an executable or a shared library is linked with the
\code{-B direct} linker option, the linker emits a \emph{syminfo} table
that is parallel to the symbol table. Each entry of the syminfo table
contains the index of a \code{DT_NEEDED} entry in the dynamic section,
indicating that the corresponding symbol should be resolved to that
library at run time. A \code{DT_SYMINFO} entry in the dynamic section
gives the address of the syminfo table. At run time, the loader checks
whether the dynamic section of a file has this entry and, if it
does, uses the table to resolve the symbols of the file.

We added a Solaris-compatible two-level namespace feature to mold and
to glibc's loader, which required about 130 and 160 lines of code,
respectively.

Loaders generally ignore dynamic section entries that they do not
recognize. Therefore, a loader that does not support
\code{DT_SYMINFO} simply ignores the syminfo table and does the usual
symbol search without the hints. This makes the format compatible with
existing loaders.

The two-level namespace eliminates the linear search that we described
in \S\ref{sec:symbols} in most cases. The loader still does a
linear search in two cases. First, weak symbols are resolved by the
linear search. C++ compilers emit data such as type
information as weak symbols in every object file that uses it, and the
linker merges the copies into one, so programs assume that such data
has a single address. With the flat namespace, this also holds across
libraries, because all references are bound to the first definition in
the search list. Binding weak symbols directly would break this
property, so we keep the existing behavior.
Second, if a symbol does not exist in the library
that the syminfo table specifies, the loader falls back to the linear
search. This allows a symbol to be
moved from one library to another without breaking binary
compatibility.

The two-level namespace affects an ELF feature called \emph{symbol
interposition}. With the flat namespace, an executable or a library
can intercept references to a symbol of another library by defining it
earlier in the symbol search list. For example, if \code{libfoo.so}
defines \code{malloc} and \code{free} and comes before \code{libc.so}
in the search list, all calls to these functions, including those
within \code{libc.so}, are resolved to \code{libfoo.so} rather than to
\code{libc.so}. With the two-level namespace, however, these calls are
bound to \code{libc.so} at link time, so \code{libfoo.so} can no longer
intercept them.

Solaris provides a few workarounds, and we support two of them. A
library becomes an \emph{interposer} if it is built with the
\code{-z interpose} linker option or if it is loaded with \code{LD_PRELOAD}.
The loader looks up each symbol in the interposers first and then in
the library that the syminfo table specifies. Therefore, with the
two-level namespace, symbol interposition is no longer the default
but an opt-in feature for each library.

\subsection{Parallel loading}
\label{sec:loader}

Even with the two-level namespace and page-in linking, mapping libraries
and resolving symbols still account for a large part of the
load time. We parallelize these two steps.

\subsubsection{Parallel mapping}
Starting from the executable, the loader follows \code{DT_NEEDED}
entries recursively to find the libraries to map. For FFmpeg,
mapping takes about 18\,ms with the unmodified loader.

The kernel serializes \code{mmap} calls with a per-address-space
lock, \code{mmap_lock}. Even so, one thread can parse a library's
dynamic section while another calls \code{mmap}.
To exploit this overlap, our loader creates two helper threads at
startup. It runs before libc is initialized, so it calls \code{clone}
directly instead of using \code{pthread_create}. All three threads,
including the main thread, run the same loop: they take a library name
from a shared work queue, locate and open the file, map its segments,
read its dynamic section, and enqueue its dependencies.

With three threads, this step is 2.5x faster for FFmpeg than
with one thread. A fourth thread reduces the mapping time by only 4\%,
as contention for \code{mmap_lock} becomes the bottleneck.
The threads map libraries in a nondeterministic order, but the
observable behavior of the loader remains unchanged.

\subsubsection{Parallel symbol resolution}
Although the two-level namespace eliminates the need to search
multiple libraries for most symbols, symbol resolution still takes
time. For each undefined symbol, the loader must hash its name, probe
the on-disk hash table of the library that it is bound to, and
compare its name against those of the symbols in the corresponding
hash bucket. For Blender, this takes about 0.19\,\textmu s per symbol, or
38\,ms in total.

Since almost all symbols can be resolved independently, symbol
resolution is largely embarrassingly parallel. We parallelize it at
file granularity using the main thread and three helper threads. The
executable and all its libraries are initially placed in a shared work
queue. Each thread takes files from the queue and resolves their
symbols. The helper threads skip the few symbols that require serial
resolution, leaving them to the main thread.
IFUNC symbols are one such case. They are resolved by calling a
resolver function provided by the library. Since these functions are
not guaranteed to be thread-safe, they must be called serially. With
four threads, Blender loads 1.5x faster than with one thread.

The helper threads exit before the loader calls the first initializer,
so the program starts with a single thread, as before.

\subsection{Removing boilerplate initializers}
\label{sec:boilerplate}

Most libraries have nothing to initialize at startup. Nevertheless,
almost every ELF file contains two boilerplate initializers that
the toolchain adds. Of
the 319 files that FFmpeg loads, for example, 271 have only the
boilerplate initializers. Calling them causes page faults, even though
they do nothing useful, so we get rid of them as follows.

The first boilerplate initializer is \code{_init}, the function that the
\code{DT_INIT} entry points to. This function is constructed from
multiple object files. The startup file \code{crti.o}, which is passed
to the linker as the first file, defines the \code{_init} symbol and
provides the prologue of the function in the \code{.init} section.
Another startup file, \code{crtn.o}, is passed as the last file and
provides the epilogue. Any code that other files put in \code{.init} is
laid out between the two and runs as part of the function. This is a
tricky way to construct a single function, but that is how it works.

The prologue in \code{crti.o} is followed by code that calls
the weak symbol \code{__gmon_start__} if it is defined. Only the
profiler's startup file \code{gcrt1.o} defines it, and that file is
linked only into programs built with the \code{-pg} compiler option.
We removed this profiler support from the normal execution path by
making \code{gcrt1.o} itself call \code{__gmon_start__}.
With this change, \code{_init} becomes effectively empty, consisting
only of the prologue immediately followed by the epilogue.
We then changed the linker to check the contents of \code{.init}. If
they match the empty function, the linker treats the section as if it
did not exist and does not emit \code{DT_INIT}.

The second initializer is \code{frame_dummy}, an initializer for GCC's
software transactional memory extension. GCC's startup file
\code{crtbegin.o} puts a pointer to \code{frame_dummy} in
\code{.init_array} so that the loader calls it at load time.
However, \code{frame_dummy} rarely does anything, because very few
programs, if any, use this extension, which has not been maintained for
a long time.
A GCC developer proposed to remove it in
2023~\cite{pinski23gnutm}, but it is still there, and \code{frame_dummy}
still runs at every process startup.
We rebuilt \code{crtbegin.o} with a configure option that removes its
transactional memory support.

With these changes, most libraries have no initializer at all. For FFmpeg,
the loader now calls 84 initializer functions instead of 697. This suggests that
the startup files have received little attention for a long time. Dead
code is not free, and everybody pays a small cost for a GCC feature that
almost no one uses.

\subsection{Making dynamic section read-only}
\label{sec:rodynamic}

The linker normally places \code{.dynamic} in a writable data segment.
The loader fixes the entries that contain link-time addresses by adding
the base address, so that they hold the correct run-time addresses.
The issue is that there is in practice no program
that reads the dynamic entries that the loader fixed, yet updating
the dynamic section at load time adds the following costs to program
loading.

\begin{enumerate}
\item A writable dynamic section causes an additional page fault when
the loader reads it, because it has to be placed on a different page
from the read-only data that the loader normally accesses for dynamic
linking.

\item Writing to the dynamic section causes a copy-on-write fault.
The fault is more expensive when the loader has multiple threads
(\S\ref{sec:loader}), because the kernel has to interrupt the other
processors running the same process to flush the page from their
TLBs (a TLB shootdown).

\item The dynamic section is likely to be on a page that has
relocations, and \code{mfixup} cannot apply relocations lazily to a page
that has already been written to. An \code{mfixup} call applies relocations
to such a page eagerly, which makes the system call slower.
\end{enumerate}

To avoid these costs, we link shared libraries with
\code{-z rodynamic} to make \code{.dynamic} read-only. With this option,
the linker places it near the beginning of the file, so that it is
likely to be on the same page as the other data structures that the loader
reads anyway. The loader does not fix the dynamic entries if the section
is in a read-only segment.
We keep \code{.dynamic} of an executable writable because
the loader has to write a value into its \code{DT_DEBUG} entry for debuggers.
With this change, \code{ffmpeg -version} finishes in 25.4\,ms instead of
28.6\,ms. It causes about 430 fewer page faults, and the number of TLB
shootdown interrupts falls from 1,314 to 138.

\section{Performance Evaluation}
\label{sec:eval}

We implemented our design by modifying Linux 7.2, the loader in
glibc 2.44, and mold 3.0.0. We wrote the patches mainly with Claude
Code (Fable 5.2). Table~\ref{tab:sizes} summarizes the sizes of our changes.

We evaluate the speed and memory consumption of our system with the
twelve programs of \S\ref{sec:survey} on Fedora~45. The programs
and all the libraries that they depend on come from 357 source packages. We
rebuilt these packages with the modified linker and startup files
and installed them into a directory, where we run the programs with
\code{chroot}. We did not change the source packages, the compiler or
its options. One library needed a different link option: the
memory allocator of TBB replaces \code{malloc} of libc, so we linked it
with \code{-z interpose} (\S\ref{sec:twolevel}). All programs work as
before, except that they start faster.
For comparison, we built the same packages in the same way with the
same linker, but without our linker options and startup files, and
installed them into another directory together with Fedora's own glibc
and compiler libraries. We call it the stock system.

We run the experiments on an AMD Ryzen Threadripper 7980X with frequency
boost disabled. Both systems run on the same kernel, Linux 7.2.11
with our patch. Unless otherwise stated, we use one hardware thread
on each of eight of the 64 cores and report medians of 200 runs.
The run time of a
program varies by about 1\% depending on which physical pages hold its
files, so we clear the page cache after every 20 runs to measure ten
different placements. The first run after clearing the cache is not
counted.

\subsection{Startup time}

\begin{figure*}[t]
\centering
\begin{tikzpicture}[x=1mm,y=1mm,font=\footnotesize]
  \def\barw{3.6}
  \def\bargap{1.5}
  \def\pairp{13.0}
  \def\xoff{3.0}
  \def\mmperms{0.95}
  \def\axisskip{8.0}
  \foreach \sty/\lab [count=\n] in {oth/Other, ini/Initializers,
      rel/Relocation, sym/Symbol resolution, maps/Mapping} {
    \pgfmathsetmacro\y{\mmperms*50-1.7-3.6*\n}
    \draw[\sty] (5,\y) rectangle (8,\y+2.2);
    \node[anchor=west,inner sep=0] at (9,\y+1.1) {\lab};
  }
  \foreach \prog/\vl/\vs/\vr/\vi/\vo/\fold/\pidx/\isours/\tot in {
      Clang/0.63/3.13/3.55/1.65/0.22/1/1/0/9.2,
      Clang/0.42/0.55/0.58/1.69/0.14/1/1/1/3.4,
      rustc/0.62/3.18/4.21/1.93/0.24/1/2/0/10.2,
      rustc/0.42/0.27/0.60/1.93/0.14/1/2/1/3.4,
      Node.js/0.64/8.08/2.90/0.94/0.18/1/3/0/12.8,
      Node.js/0.40/1.85/1.10/0.99/0.14/1/3/1/4.5,
      GIMP/5.44/13.73/3.04/0.91/0.69/1/4/0/23.8,
      GIMP/1.91/0.28/1.35/0.75/0.56/1/4/1/4.8,
      Okular/5.34/16.99/4.16/1.27/0.75/1/5/0/28.5,
      Okular/1.90/0.81/1.79/1.38/0.61/1/5/1/6.5,
      Octave/4.38/21.45/3.63/4.58/0.57/1/6/0/34.6,
      Octave/1.82/0.27/1.91/4.58/0.49/1/6/1/9.1,
      Wireshark/2.13/3.76/28.18/1.00/0.76/1/7/0/35.8,
      Wireshark/0.97/0.26/0.82/0.87/0.27/1/7/1/3.2,
      LibreOffice/7.29/25.32/6.79/1.90/1.07/1/8/0/42.3,
      LibreOffice/2.58/0.50/1.96/1.88/0.83/1/8/1/7.8,
      Inkscape/7.17/26.64/6.49/2.04/0.95/1/9/0/43.3,
      Inkscape/2.42/0.34/2.19/1.82/0.72/1/9/1/7.5,
      FFmpeg/17.89/69.13/8.16/5.31/3.18/8/10/0/104,
      FFmpeg/5.15/4.73/3.14/4.65/2.52/8/10/1/20.2,
      mpv/19.92/84.13/8.94/5.76/3.70/8/11/0/122,
      mpv/5.53/5.58/3.38/5.01/2.94/8/11/1/22.5,
      Blender/27.08/225.64/20.73/38.10/5.34/8/12/0/317,
      Blender/7.48/7.36/6.71/38.12/4.26/8/12/1/63.9} {
    \pgfmathsetmacro\xp{\xoff+\pairp*(\pidx-1)+(\pidx>9)*\axisskip
      -(\pidx==7)*0.85+(\pidx==8)*0.85}
    \pgfmathsetmacro\x{\xp+\isours*(\barw+\bargap)}
    \pgfmathsetmacro\mslen{\mmperms/\fold}
    \pgfmathsetmacro\ya{\mslen*\vl}
    \pgfmathsetmacro\yb{\mslen*(\vl+\vs)}
    \pgfmathsetmacro\yc{\mslen*(\vl+\vs+\vr)}
    \pgfmathsetmacro\yd{\mslen*(\vl+\vs+\vr+\vi)}
    \pgfmathsetmacro\ye{\mslen*(\vl+\vs+\vr+\vi+\vo)}
    \fill[maps] (\x,0) rectangle (\x+\barw,\ya);
    \fill[sym] (\x,\ya) rectangle (\x+\barw,\yb);
    \fill[rel] (\x,\yb) rectangle (\x+\barw,\yc);
    \fill[ini] (\x,\yc) rectangle (\x+\barw,\yd);
    \fill[oth] (\x,\yd) rectangle (\x+\barw,\ye);
    \foreach \y in {\ya,\yb,\yc,\yd}
      \draw (\x,\y) -- (\x+\barw,\y);
    \draw (\x,0) rectangle (\x+\barw,\ye);
    \node[anchor=south,inner sep=0,font=\scriptsize]
      at (\x+\barw/2,\ye+0.7) {\tot};
    \ifnum\isours=0
      \node[anchor=base,inner sep=0] at (\xp+\barw+\bargap/2,-4.0) {\prog};
    \fi
  }
  \foreach \x/\w/\fold/\step/\last in {
      0/\pairp*8+2*\xoff+2*\barw+\bargap/1/10/4,
      \pairp*9+\axisskip/\pairp*2+2*\xoff+2*\barw+\bargap/8/100/3} {
    \draw (\x+\w,0) -- (\x,0) -- (\x,\mmperms*50);
    \foreach \k in {0,...,\last} {
      \pgfmathtruncatemacro\ms{\k*\step}
      \pgfmathsetmacro\y{\mmperms*\ms/\fold}
      \draw (\x,\y) -- (\x-0.8,\y);
      \node[anchor=east,inner sep=0] at (\x-1.4,\y) {\ms};
    }
  }
  \node[rotate=90,anchor=south,inner sep=0] at (-6.2,\mmperms*25)
    {Load time (ms)};
\end{tikzpicture}
\caption{\label{fig:startup}Load time of the twelve programs on the stock
system (left bars) and on ours (right bars).}
\end{figure*}
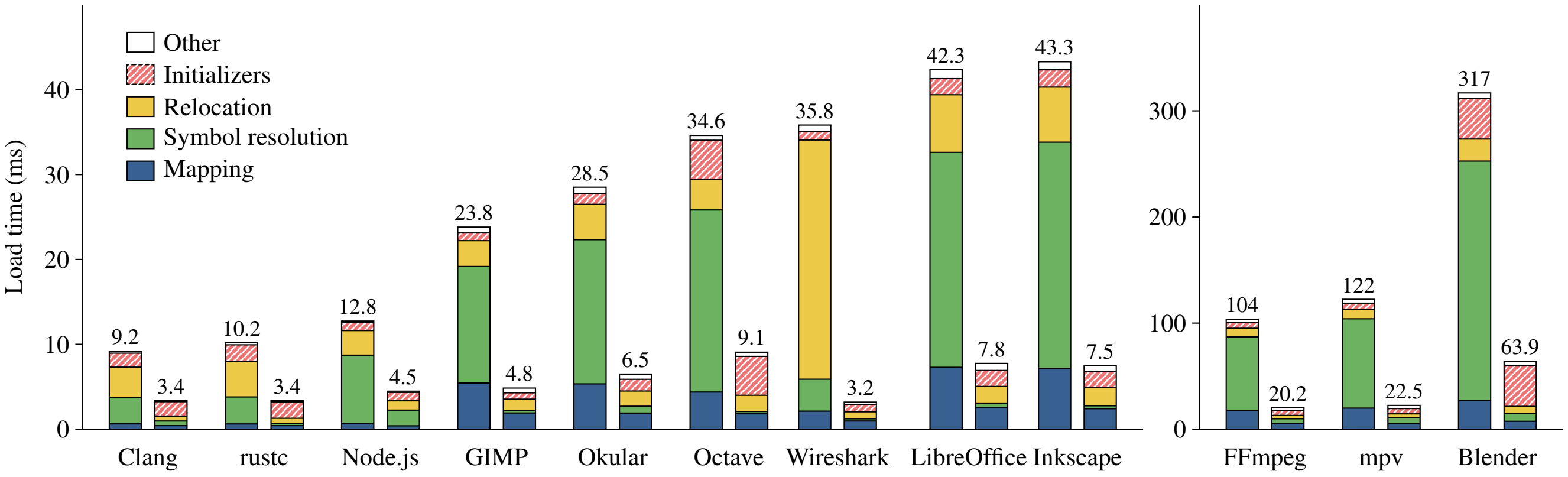

Figure~\ref{fig:startup} shows the load time of the twelve programs on
the stock system and on ours, divided into the same parts as in
Figure~\ref{fig:breakdown}. Our system loads the programs 2.7x to 11x
faster than the stock system.
Mapping, symbol resolution and relocation take less time in every
program. Libraries that an initializer loads with
\code{dlopen} benefit as well.
The time of the initializers changes by less than 1\,ms in every
program, as expected.
Even with a single thread, our system loads the
twelve programs 1.7x to 6.7x faster than the stock system.

The time saved in loading shortens the whole run as well.
Table~\ref{tab:jobs} shows the time of the whole run of a short job for
eleven of the twelve programs. We left out Okular because it is a
document viewer and has no batch mode. We measured the time in the
parent process, from \code{fork} to the return of \code{wait}. Our
system saves 2 to 60\% of the time of these jobs.
For GIMP, the time saved over the whole job far exceeds the time
saved in loading GIMP itself (Figure~\ref{fig:startup}). This is
because, even to resize a single image, it loads additional libraries
with \code{dlopen} and starts several plug-ins as separate processes.
Our system speeds up both operations.

Our changes make little difference to programs that have only a few
small libraries. For example, \code{bash}, \code{git} and \code{gcc}
load 12 to 21\,\textmu s slower on our system. This small difference
comes from extra work that our loader does at startup, such as
asking the kernel for the number of available processors.

Files built with our modified toolchain load and work on an unmodified
system. With Fedora's unmodified loader, the twelve programs load no
slower than with Fedora's own files.

\begin{table}[t]
\centering
\small
\begin{tabular}{@{}lrrr@{}}
\toprule
 & Kernel & Loader & Linker \\
\midrule
Chained fixups and page-in linking  & 854 &   412 & 387 \\
Two-level namespace                &  -- &   162 & 130 \\
Parallel mapping                   &  -- &   890 &  -- \\
Parallel symbol resolution         &  -- &   240 &  -- \\
Thread support                     &  -- &   297 &  -- \\
Other                              &  -- &     5 &  51 \\
\midrule
Total                              & 854 & 2,006 & 568 \\
\bottomrule
\end{tabular}
\caption{\label{tab:sizes}Sizes of our changes in lines of code, excluding
tests, comments and blank lines.}
\end{table}

\begin{table}[t]
\centering
\small
\setlength{\tabcolsep}{3.5pt}
\begin{tabular}{@{}llrrr@{}}
\toprule
Program & Job & Stock & Ours & Saving \\
\midrule
Clang       & Compile a small C file     &    25.3 &    19.3 & 24\% \\
rustc       & Compile a small Rust file  &   367.1 &   359.1 &  2\% \\
Node.js     & Run a small script         &   150.7 &   141.2 &  6\% \\
GIMP        & Resize a small image       &   2,389 &   2,116 & 11\% \\
Octave      & Run a small script         &   166.3 &   139.7 & 16\% \\
Wireshark   & Print a packet capture     &   132.2 &   116.0 & 12\% \\
LibreOffice & Convert a text file to PDF &   302.3 &   257.9 & 15\% \\
Inkscape    & Convert an SVG to PNG      &   152.0 &   116.0 & 24\% \\
FFmpeg      & Encode ten small frames    &   249.7 &   165.9 & 34\% \\
mpv         & Decode a two-second video  &   164.7 &    65.6 & 60\% \\
Blender     & Build a mesh from a script &   824.9 &   573.3 & 31\% \\
\bottomrule
\end{tabular}
\caption{\label{tab:jobs}Time of the whole run of a short job, in
milliseconds. The times are medians of 100 runs.}
\end{table}

\subsection{Memory usage}

Table~\ref{tab:memory} shows the private dirty memory of the twelve
programs at exit when they return from \code{main} immediately.
Our system reduces it by 26 to 76\%. These figures take into account
the memory that the kernel allocates for \code{mfixup}, 2~bytes per
page and 4 to 5~bytes per import.

On the stock system, every page that contains a relocation is part of
this memory.
On our system, the programs have less private dirty memory for two
reasons. First, a page that a program never accesses is not relocated
at all. Most of the saving comes from such pages. Second, a page that a
program only reads is relocated by the kernel but does not count as
dirty, because the kernel can drop it under memory pressure.
Such pages account for the rest of the saving,
0.2 to 1.5\,MiB per program.

\begin{table}[t]
\centering
\small
\setlength{\tabcolsep}{3.5pt}
\begin{tabular}{@{}lr@{\hspace{5mm}}rr@{\hspace{5mm}}r@{}}
\toprule
 & \multicolumn{1}{c@{\hspace{5mm}}}{Stock}
 & \multicolumn{2}{c@{\hspace{5mm}}}{Ours} & \\
\cmidrule(lr{5mm}){2-2}\cmidrule(lr{5mm}){3-4}
Program & Private dirty & Private dirty & Kernel & Saving \\
\midrule
Clang       &  4.75 &  1.31 & 0.11 & 70\% \\
rustc       &  5.79 &  1.26 & 0.12 & 76\% \\
Node.js     &  2.88 &  1.16 & 0.25 & 51\% \\
GIMP        &  4.10 &  0.73 & 0.27 & 76\% \\
Okular      &  4.25 &  1.01 & 0.41 & 67\% \\
Octave      &  4.12 &  1.41 & 0.35 & 57\% \\
Wireshark   & 45.53 & 26.88 & 0.14 & 41\% \\
LibreOffice & 21.66 & 15.54 & 0.43 & 26\% \\
Inkscape    &  8.70 &  3.54 & 0.50 & 54\% \\
FFmpeg      & 11.94 &  2.36 & 0.54 & 76\% \\
mpv         & 12.82 &  2.68 & 0.56 & 75\% \\
Blender     & 56.05 & 37.27 & 1.27 & 31\% \\
\bottomrule
\end{tabular}
\caption{\label{tab:memory}Memory consumption of the twelve programs on
the stock system and on ours, in MiB. Each program is run with an option
such as \code{--version}, so that it returns from \code{main}
immediately. The ``Kernel'' column shows the kernel memory that holds the
copies of the \emph{chains} and \emph{imports} arrays.}
\end{table}

\subsection{Ablation study}

To see how much each technique contributes to the speedup, we disable
one technique at a time and measure the load time. Since our implementation
combines page-in linking and chained fixups, we separate the two as follows.
To disable page-in linking, we have the loader apply the chained
fixups at startup instead of leaving them to the kernel.
To disable chained fixups, we have the kernel apply relocations
using information from the regular ELF relocation tables, RELR and RELA.
For RELR, the loader passes the table to the kernel as is.
For RELA, it resolves the symbols, groups the resulting values and
offsets by page, and passes them to the kernel.

\begin{table}[t]
\centering
\small
\setlength{\tabcolsep}{3pt}
\begin{tabular}{@{}lrrrrrrr@{}}
\toprule
 & Two- & Page- & Chained & \multicolumn{2}{c}{Parallel} & Boiler- & Read- \\
Program & level & in & fixups & Maps & Syms & plate & only \\
\midrule
Clang       &    4 &    74 & 23 &  2 & 65 &  1 &  4 \\
rustc       &   14 &    92 & 27 &  1 & 38 &  1 &  4 \\
Node.js     &   20 &    16 & 26 &  2 & 32 &  1 &  2 \\
GIMP        &   51 &    37 & 26 & 37 & 81 & 15 & 22 \\
Okular      &   41 &    20 & 29 & 26 & 92 &  9 & 14 \\
Octave      &  165 &    16 & 22 & 14 & 27 &  6 &  9 \\
Wireshark   &    8 &   796 & 42 & 16 & 55 &  7 & 15 \\
LibreOffice &   61 &    49 & 39 & 30 & 76 & 11 & 16 \\
Inkscape    &   69 &    41 & 65 & 32 & 65 & 13 & 18 \\
FFmpeg      &   51 &    29 & 17 & 40 & 28 & 16 & 14 \\
mpv         &   57 &    28 & 16 & 42 & 42 & 16 & 13 \\
Blender     &  136 &    14 & 10 & 21 & 52 &  7 &  5 \\
\midrule
Median      &   51 &    33 & 26 & 23 & 53 &  8 & 14 \\
\bottomrule
\end{tabular}
\caption{\label{tab:ablation}Slowdown of the load time in percent when
one technique is disabled.}
\end{table}

Table~\ref{tab:ablation} shows the slowdown of each program.
Page-in linking is particularly effective for programs with many
relocations. Without it, Wireshark takes 9.0x longer to load.
Parallel symbol resolution and chained fixups both help all twelve
programs. Each program has tens of thousands of symbols to resolve,
so there is plenty of work to divide among threads.
Chained fixups save the loader the work of converting RELA entries
into a form that the kernel can use.

The other four techniques remove costs
that grow with the number of libraries. Parallel mapping, for example,
makes a difference of 2\% or less for Clang, rustc and Node.js, because
they load only about a dozen libraries. On the other hand, the difference is
about 40\% for FFmpeg and mpv, as they load more than 300. The two-level
namespace matters most for Octave and Blender. In
both programs, an initializer loads large libraries with \code{dlopen}. Such
libraries are at the end of the search list, so their symbols take the
longest to find without the two-level namespace.

Removing boilerplate initializers and making the dynamic section
read-only each save only one or two page faults per library. Still, the
load time is 8\% and 14\% longer without them in the median. This shows
how expensive page faults are.

\subsection{Cost of PIE}

A position-dependent executable (PDE) is loaded at a fixed address, so
the linker has already applied almost all of its relocations. A PIE is
loaded at a random address, so its relative relocations have to be
applied at every start (\S\ref{sec:relocation}). This cost adds up when
a program is started many times.

\begin{table}[t]
\centering
\small
\setlength{\tabcolsep}{3.5pt}
\begin{tabular}{@{}lrrrr@{}}
\toprule
 & \multicolumn{2}{c}{Stock} & \multicolumn{2}{c}{Ours} \\
\cmidrule(lr){2-3}\cmidrule(l){4-5}
 & PDE & PIE & PDE & PIE \\
\midrule
\code{opt --version} (ms)  &   8.5 &  15.1 &   8.4 &   8.9 \\
Test suite (s)             &  65.7 &  85.4 &  65.1 &  65.6 \\
CPU time of the suite (s)  & 1,962 & 2,594 & 1,939 & 1,956 \\
\bottomrule
\end{tabular}
\caption{\label{tab:pie}Time of \code{opt --version} and LLVM's test
suite with PDEs and PIEs.}
\end{table}

We ran the test
suite of LLVM 15.0.7, a release from the time when LLVM developers
reported the slowdown by PIEs~\cite{llvm-pie-testing}. The suite runs
49,293 tests. The test scripts contain 182,152 commands, many of which
start large LLVM tools that load more slowly as PIEs.
Table~\ref{tab:pie} shows the time of one start of \code{opt}, LLVM's
optimizer, and the time of the whole suite. The times of the suite are
medians of five runs on 32 cores. On the stock system, the suite takes
30\% longer when the LLVM executables are PIEs than when they are PDEs.
On our system, it takes only 0.8\% longer. The CPU time of
the suite shows the same. PIEs take 32\% more CPU time than PDEs on the
stock system and 0.9\% more on our system.

After their report, the LLVM developers reduced the slowdown by changing
LLVM's instruction tables so that they contain fewer pointers. Such a
change requires developers to pay careful attention to relocations and
to rewrite their code. With page-in linking, a program that has many
statically initialized pointers starts fast without any special care.

\section{Related Work}
\label{sec:related}

\paragraph{Chained fixups.} The idea of chaining
relocations through the words that they relocate dates back to at least
1957~\cite{wilkes57preparation,cdc63gass}, although early systems chained references to the
same symbol rather than relocations within the same page. By 1996, the
executable format of OS/2 supported per-page chains of
relocations~\cite{ibm96lx}. Today, macOS uses chained
fixups~\cite{apple-wwdc22-linkfast}. We are
not aware of any current system other than Apple's that uses them.
To our knowledge, ours is the first chained fixup format for ELF. Unlike the
format of macOS, whose files do not load on older
systems~\cite{apple-xcode13}, ours is backward compatible.

\paragraph{Page-in linking.} Applying relocations at page-fault time
is not unusual. OS/2 did so as early as
version~2.0~\cite{deitel92os2}, and Windows~95
did the same for relative
relocations~\cite{chen04win95rebase}, because memory
was scarce in the 1990s. The Windows~NT family did not,
since DLLs were usually loaded at their preferred addresses anyway,
as with prelinking. Windows reintroduced the technique
with ASLR~\cite{chen16aslr}.
macOS~13 added it as well~\cite{apple-wwdc22-linkfast}.

On Linux, Zussman et al.\ used
bpf\_fault to implement page-in linking for relative relocations in
existing ELF files~\cite{zussman26bpffault}. Without
chained fixups, their loader pins the relocation table in
memory and passes its address to the kernel, so that the table is
always available when the kernel applies relocations. Our first
prototype used bpf\_fault as well
(\S\ref{sec:mfixup}).

\paragraph{Prelinking.} Prelinking~\cite{jelinek04prelink}
eliminates much of the work
of dynamic linking by resolving symbols and applying relocations
before a program is executed. This comes at the cost of
fixing library addresses in advance, which defeats ASLR.
The result is also specific to the libraries installed on a
system, so prelinking has to be redone whenever any of them is updated.

MatR~\cite{zakaria25matr} speeds up loading by precomputing symbol bindings
for each application. The results are
stored in a table on disk and used until the application or any of its
dependencies changes.
At startup, the loader uses the
table to apply relocations without performing symbol lookup.
Unlike prelinking, MatR supports ASLR, because the table contains
offsets within files rather than absolute addresses.

Our approach neither fixes library
addresses nor requires precomputation for a particular set of
installed libraries.

\paragraph{Two-level namespace.} Among the major executable formats,
ELF is the exception in that it uses a flat namespace by default.
PE/COFF (Windows)~\cite{ms-pe}, Mach-O (macOS)~\cite{apple-machotopics}
and XCOFF (AIX)~\cite{ibm-xcoff} use a two-level namespace.
Solaris added it to ELF in
2000~\cite{oracle-direct,sun-solaris8-supplement} and enabled it for
its core system libraries in 2008~\cite{solaris08osnet},
although it is not the linker's default for user programs. A two-level
namespace was proposed for Linux in 2005~\cite{meeks05bdirect} but was
not adopted by glibc. One objection was that prelinking was more
efficient~\cite{drepper05bdirect}, which is no longer a valid argument
because prelinking has been abandoned.
We reuse Solaris's extension.

Some systems go further and bind a symbol by its position in the
library's export table, so that the loader does not even have to
compare symbol names. Windows can import a symbol by its
ordinal~\cite{ms-pe}, and OpenVMS does the same in its ELF
images~\cite{vsi-linker}. The ordinals become part of the
library's ABI, and its developers have to maintain a mapping from
symbol names to ordinals. We do not go that far because of this maintenance burden.

\paragraph{Symbolic binding.} The linker option
\code{-Bsymbolic-}\allowbreak\code{functions} can be seen as a special case of the
two-level namespace.
With this option, functions that a library both imports and exports are
bound to its own definitions at link time instead of being resolved at
load time.
This reduces the number of symbols that the loader has to resolve, but
it restricts symbol interposition.
To our knowledge, Ubuntu is the only major Linux
distribution that builds its packages with this option by default.
When we
tested an earlier version of our prototype on Ubuntu~26.04, the twelve
programs loaded 2.4x to 13x faster, indicating that the
rest of the loader's work is still large.

\paragraph{Parallel loading.} The Windows loader has been multithreaded
since Windows~10. It maps DLLs and resolves their
imports with worker threads and then runs their initializers on
one thread~\cite{yosifovich17winternals,tang17parallel}. We are not
aware of any other loader that uses multiple threads.

\paragraph{Compact relocation formats.} Android's packed
relocations~\cite{android15packed} and RELR~\cite{chaudhry17relr} reduce
the size of ELF relocation tables. Chained fixups need even less space
because they are stored at the places that they relocate.
We keep the regular relocation tables for compatibility, which makes
our files larger (\S\ref{sec:chain}). The loader skips the redundant
entries, however, so the increase in file size does not translate into
an increase in memory usage at startup.

\paragraph{Reducing the need for relocations.} C++ vtables are a major
source of relocations, because they contain pointers to member
functions. An alternative C++ ABI
implemented by Clang represents vtable entries as relative offsets
rather than absolute pointers~\cite{chan21relvtables}, eliminating the
need to relocate those entries at load time. Adopting it changes the ABI
of classes with virtual functions, so all C++ programs and libraries have
to be recompiled with it.
Our approach retains the existing C++ ABI and makes its relocations cheaper.

\section{Discussion}
\label{sec:discussion}

\paragraph{Should the flat namespace remain the default?}
Symbol interposition has been part of dynamic linking on Unix since
SunOS~4.0 in 1988~\cite{gingell87shared}. ELF inherited this behavior,
but it has often been criticized because unintended interposition can
have surprising consequences. The glibc
manual advises applications not to use symbol
interposition~\cite{glibc-hardening}. When Solaris enabled the two-level
namespace for its system libraries, an original member of
Sun's linker group wrote in the announcement that ``given the ability to
time travel, direct binding would probably have been the only model for
symbol binding''~\cite{solaris08osnet}. We believe that ELF has a flat
namespace not out of necessity but for historical reasons, and that it
has simply stayed that way.

We implemented the two-level namespace to make loading faster and did
not evaluate its effect on unintended interposition, but we see no
reason why Linux cannot do the same as Solaris. macOS switched from a
flat namespace to a two-level namespace in
Mac OS X~10.1~\cite{apple-machotopics}, and we could not find evidence
that it caused trouble. Rebuilding an entire Linux distribution with the
two-level namespace to see what would break is left as future work.

\paragraph{Dealing with slow initializers.} Dynamic initialization of
global variables is generally considered something to avoid. The coding
guidelines of Google and LLVM discourage
it~\cite{google-cppguide,llvm-codingstandards}, and LLVM's guideline
gives the startup time of programs as a reason. However,
libraries with slow initializers are not rare. Fixing an initializer is
the work of its application or library, not of the loader. Still, the
loader may be able to help developers identify and remove slow
initializers, for example by providing better diagnostics. We leave
it for future work.

\paragraph{Portability.} We implemented and evaluated our
techniques only on x86-64, but none of them is specific to it.
On an architecture whose smallest page is larger than 4\,KiB, such as 64-bit
SPARC with its 8\,KiB pages, the \emph{next} field of a chained fixup
has to be wider. This can easily be done by shrinking the other fields
slightly. Relocations that no longer fit
stay only in the regular relocation table, so this is
generally safe.

ELF defines two formats for relocation tables. A RELA entry holds an
explicit addend, whereas a REL entry keeps the addend in the word to be
relocated. In the latter case, the loader \emph{adds} the computed value
to that word instead of overwriting it. Since chained fixups are stored
in the words to be relocated, they are backward compatible only on
architectures with RELA. Among the architectures glibc supports, only
x86-32, ARM32, MIPS32 and MIPS64 use REL. These architectures
can still benefit from the other techniques, such as the
two-level namespace and parallel symbol resolution.

\section{Conclusion}

We have presented a design that makes program loading on Linux faster by
changing how the linker, the loader and the kernel share the work. The
linker records which library defines each imported symbol, the kernel
applies the relocations of a page when the page is first accessed, and
the loader does what remains with multiple threads. With our prototype,
twelve large programs load 2.7x to 11x faster. When they return from
\code{main} immediately, they exit with 26 to 76\% less private dirty
memory. ASLR and eager binding
stay enabled, and files with our ELF extensions still load on an unmodified
system. Most of the cost of dynamic linking that programs pay today is
therefore not inherent. It comes from making the loader do all the work
alone, every time a program starts.

\bibliographystyle{plain}
\bibliography{references}

\end{document}